\documentclass[aps,prl,twocolumn,superscriptaddress,longbibliography,floatfix]{revtex4-2}

\usepackage{amsmath}
\usepackage{amssymb}
\usepackage{bm}
\usepackage{graphicx}
\usepackage{hyperref}

\begin{document}

\title{Axion-Induced Homoclinic Chaos of a Charged Particle in a Magnetic Field}

\author{M.W. AlMasri}
\email{mwalmasri2003@gmail.com}
\affiliation{Wilczek Quantum Center, School of Physics and Astronomy, Shanghai Jiao Tong University, Minhang, Shanghai, China}

\begin{abstract}
The Landau problem is the textbook example of integrable charged-particle motion. We show that an oscillating classical axion background can break this integrability in a calculable way. In a current-free trap the axion-modified Amp\`ere law gives an electric field \emph{parallel} to the magnetic field; its amplitude and spatial profile are fixed by the global sources and boundary conditions, which we parametrize by an efficiency $\eta$ and a profile $h(z)$. In a trap whose on-axis field has a central maximum, the guiding-centre motion reduces to a double-well oscillator with this field-aligned drive. The Melnikov method gives a closed-form threshold for a transverse homoclinic tangle, $g_{a\gamma}\theta_0>g_c/\eta$, in terms of $\omega_c$, the perpendicular speed and the drive frequency, and shows that the drive profile changes the threshold by tens of percent relative to the standard Duffing result. Full three-dimensional Lorentz-force integrations reproduce the energy-gain function to $5$--$10\%$, the threshold to $\simeq3\%$, and the stroboscopic phase space of the reduced model. For dark-matter axion parameters the threshold lies far above the available amplitude, so the result concerns axion-motivated driven guiding-centre dynamics (effective-$\theta$ systems), not a dark-matter signal.
\end{abstract}

\maketitle

\textit{Introduction.}---A charged particle in a uniform magnetic field executes cyclotron motion, and any additional motion along the field is free: the Landau problem is integrable \cite{landau1930}. Axion electrodynamics \cite{wilczek1987} adds the term $g_{a\gamma}\theta\,\mathbf E\!\cdot\!\mathbf B$ to the Lagrangian and so couples the electromagnetic field to a pseudoscalar $\theta(\mathbf r,t)$. A static homogeneous $\theta$ is invisible, but a time-dependent one acts as a source of electromagnetic fields \cite{sikivie1983}. A natural question is whether such a background destroys the integrability of the Landau problem in a controlled, quantitative way.

A short route to chaos is to note that the axion-induced field drives the motion along $\mathbf B$, and that motion along a field with a longitudinal gradient is a one-dimensional oscillator which, when periodically driven, is chaotic by Melnikov's theorem \cite{melnikov1963,guckenheimer1983,wiggins1990}. Two steps need care: what electric field the axion actually induces, which depends on global boundary conditions \cite{ouellet2019}, and whether the longitudinal motion \emph{is} a driven double-well oscillator, and with which parameters. That is the content of this Letter. We (i) state the induced field and the role of boundary conditions, (ii) reduce the three-dimensional Lorentz-force problem to a one-dimensional parallel equation using the adiabatic invariance of the magnetic moment, (iii) compute the Melnikov function of the \emph{reduced} problem, which differs from that of the standard driven Duffing oscillator \cite{holmes1979,moon1979} through the spatial profile of the drive, and (iv) verify the reduction against direct integration of the full Lorentz force. Charged-particle trajectories in an axion background have been studied for linear motion \cite{trajectory2024}; the nonlinear dynamics treated here has, to our knowledge, not been analysed.

\textit{Axion-induced field.}---Take $\theta=\theta_0\cos\omega_at$ and a static external field $\mathbf B(\mathbf r)$ produced by coils. In Heaviside--Lorentz units with $\hbar=1$ and $c$ explicit only where needed ($\theta$ is the dimensionful axion field, so $g_{a\gamma}\theta$ is dimensionless, with $g_{a\gamma}$ in ${\rm GeV}^{-1}$), the axion-modified Amp\`ere law is $\nabla\times\mathbf B-\partial_t\mathbf E=\mathbf J+g_{a\gamma}\dot\theta\,\mathbf B$ \cite{wilczek1987}: the axion acts as an effective current $\mathbf J_{\rm eff}=g_{a\gamma}\dot\theta\,\mathbf B$. In a current-free region where $\mathbf B$ is curl-free, $\mathbf E=-g_{a\gamma}\theta(t)\mathbf B(\mathbf r)$ is a \emph{local} solution: it satisfies Gauss's and Faraday's laws there and is parallel to $\mathbf B$ with magnitude $\propto|\mathbf B|$. It is, however, not in general the solution selected by the global problem: it violates Faraday's law at the coils, and for static $\theta$ the physical field must vanish \cite{ouellet2019}. Two limits illustrate the range.

(i) \emph{$\theta$ confined to a bounded region} (an effective $\theta$ in a material). The gradients of $\theta$ at its boundary act as sources. For an infinite slab perpendicular to a \emph{uniform} $\mathbf B$ the induced surface charge gives the capacitor result $\mathbf E=-g_{a\gamma}\theta\mathbf B$, but for a bounded region in a nonuniform field $\mathbf E=-g_{a\gamma}\theta\mathbf B_{\rm ext}$ cannot hold inside (Supplemental Material): generally $\eta<1$ and $h\ne b$, to be found from the boundary-value problem.

(ii) \emph{Space-filling $\theta$} (dark matter). $\mathbf J_{\rm eff}$ sources an azimuthal $\delta B\sim g_{a\gamma}\theta_0(\omega_aL)B_0$ at first order, and $\mathbf E$ arises only through Faraday's law at second order. For an ideal solenoid of radius $R$ (with $E_z=0$ at the wall), $\delta B_\phi=\tfrac12g_{a\gamma}\dot\theta B_0r$ and $E_z=\tfrac14g_{a\gamma}\ddot\theta B_0(r^2-R^2)$, i.e.\ on axis $\eta=\tfrac14(\omega_aR/c)^2$ and a drive uniform along the axis.

We therefore write the on-axis parallel field as
\begin{equation}
E_\parallel(z,t)=-\eta\,g_{a\gamma}\theta_0B_0\,h(z)\cos(\omega_at),
\label{eq:E}
\end{equation}
with $h(0)=1$; the overall sign is a phase of the drive and does not affect the threshold. The efficiency $\eta$ and profile $h$ depend on the global geometry and must be obtained from the boundary-value problem of a given platform. Below we keep $h$ general, use $h=b(z)$, $\eta=1$ (the local solution) as an idealized profile-weighted test drive, and $h=1$ for the uniform drive of the standard Duffing problem. Either way $\mathbf E\parallel\mathbf B$ on the axis, so there is no $\mathbf E\times\mathbf B$ drift: the axion only accelerates the particle along the field line.

\textit{Reduction to a driven double-well oscillator.}---Let the trap be axisymmetric with on-axis field $B_z(0,z)=B_0\,b(z)$, $b$ even. For $r_L\ll L$ and $\omega_c\gg\omega_a,\omega_0$ (adiabaticity) the magnetic moment $\mu=mv_\perp^2/2B$ is conserved and the guiding-centre motion along the field line obeys $m\ddot z=-\mu\,\partial_zB+qE_\parallel-m\gamma\dot z$, i.e.
\begin{equation}
\begin{split}
\ddot z&=-\frac{\mu B_0}{m}\,b'(z)-\gamma\dot z\\
&\quad-\Lambda\cos(\omega_at)\,h(z),
\end{split}
\label{eq:parallel}
\end{equation}
with $\Lambda=qE_0/m=\eta\,\omega_c\,c\,g_{a\gamma}\theta_0$, $\omega_c=qB_0/(mc)$, and where $\gamma$ is a small phenomenological damping rate. The first term is the mirror force, the second is damping and the third is Eq.~\eqref{eq:E}. For a uniform field ($b\equiv1$) the mirror force vanishes and the equation is linear and integrable. A nonuniform even profile with a central maximum, $b''(0)<0$, gives an effective potential $U=\mu B_0\,b(z)$ with a saddle at $z=0$ and two wells; guiding centres on the axis stay on it by axisymmetry: on the axis $\nabla B$ and the field-line curvature are axial, so the gradient, curvature and $\mathbf E\times\mathbf B$ drifts, which are azimuthal off axis, vanish. The leading $Z_2$-symmetric normal form is
\begin{equation}
b(z)=1-a\,\frac{z^2}{L^2}+b_4\,\frac{z^4}{L^4},\qquad a,\,b_4>0,
\label{eq:profile}
\end{equation}
so that the mirror force is $\omega_0^2z-\beta z^3$ with
\begin{equation}
\omega_0=\frac{\sqrt a\,v_{\perp}}{L},\qquad \beta=\frac{2b_4\,\omega_0^2}{a\,L^2},
\label{eq:params}
\end{equation}
where $v_\perp$ is the perpendicular speed at $b=1$. This is a double-well Duffing equation whose parameters are fixed by the trap geometry and the particle; the drive profile is $h(z)=1+h_2z^2/L^2+h_4z^4/L^4$. The profile~\eqref{eq:profile} is the Taylor normal form about a field maximum; it can be realized by a coil arrangement whose on-axis field has a central hill flanked by two minima and mirror throats. Higher-order corrections change the homoclinic orbit by a regular perturbation, which cannot remove a transverse intersection once it exists.

\begin{figure}[t]
\centering
\includegraphics[width=\columnwidth]{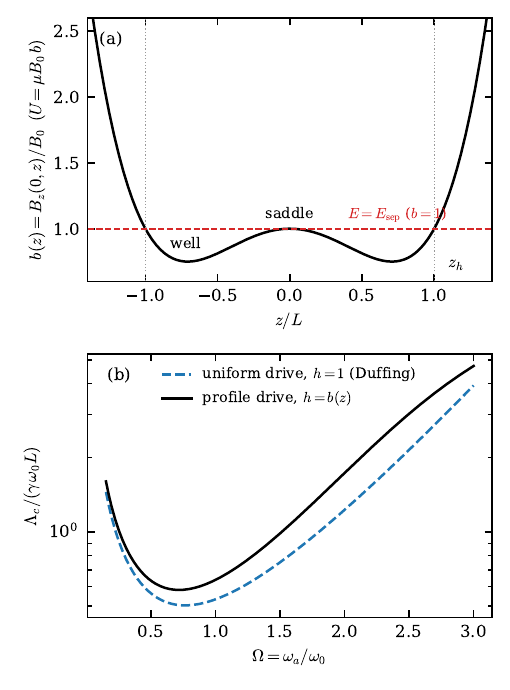}
\caption{(a) On-axis profile $b(z)=B_z/B_0$ of Eq.~\eqref{eq:profile} ($a=b_4=1$). The effective potential is $U=\mu B_0\,b$; the saddle at $z=0$ has $b=1$ and the homoclinic orbit reaches $|z|=z_h=L\sqrt{a/b_4}$. (b) Melnikov threshold $\Lambda_c/(\gamma\omega_0L)$ versus $\Omega=\omega_a/\omega_0$. Dashed: uniform drive $h=1$ (standard Duffing); solid: idealized profile-weighted drive $h=b(z)$, Eq.~\eqref{eq:threshold}.}
\label{fig:setup}
\end{figure}

\textit{Melnikov analysis.}---At $\gamma=\Lambda=0$ the saddle has the homoclinic orbit $z_0(t)=z_h\,\mathrm{sech}(\omega_0t)$ with $z_h=L\sqrt{a/b_4}$. Treating $\gamma$ and $\Lambda$ as first-order perturbations,
\begin{equation}
\begin{split}
M(t_0)=\int_{-\infty}^{\infty}\!\dot z_0\Big[&-\gamma\dot z_0\\
&-\Lambda\cos\!\big(\omega_a(t+t_0)\big)\,h(z_0)\Big]dt .
\end{split}
\end{equation}
The dissipative part is $M_d=-\tfrac23\gamma\omega_0z_h^2$. In the driven part, $\dot z_0\,h(z_0)=\tfrac{d}{dt}G(z_0)$ with $G'=h$, so an integration by parts reduces it to the Fourier transforms of $\mathrm{sech}^n$, $n=1,3,5$ (Supplemental Material), giving
\begin{align}
M_f(t_0)&=-\Lambda\,z_h\,\Omega\,\mathcal F\,P\,\sin(\omega_at_0),\label{eq:Mf}\\
\mathcal F&=\frac{\pi}{\cosh(\pi\Omega/2)},\nonumber\\
P&=1+\frac{A(1+\Omega^2)}6+\frac{B(1+\Omega^2)(9+\Omega^2)}{120},\nonumber
\end{align}
with $\Omega=\omega_a/\omega_0$, $A=h_2z_h^2/L^2$, $B=h_4z_h^4/L^4$. The factor $P$ is the effect of the drive profile: $P\equiv1$ for a uniform drive (standard Duffing). For $h=b$ ($h_2=-a$, $h_4=b_4$) one finds $P=1+\kappa(\Omega^4-10\Omega^2-11)/120$ with $\kappa=a^2/b_4$, and for $a=b_4=1$, $P=(109-10\Omega^2+\Omega^4)/120$. For $P\ne0$ and sufficiently small $\gamma,\Lambda$, the function $M(t_0)=M_d+M_f(t_0)$ has simple zeros, i.e.\ the stable and unstable manifolds intersect transversally and a Smale horseshoe exists \cite{guckenheimer1983}, if and only if $|M_f|_{\max}>|M_d|$, that is, $\Lambda>\Lambda_c$. ($P$ can change sign when $\kappa>10/3$; near $P=0$ the first-order drive term vanishes and higher-order Melnikov theory is needed. We use $a=b_4=1$, where $P\ge0.70$.) In terms of the axion coupling,
\begin{align}
g_{a\gamma}\theta_0>\frac{g_c}{\eta},\quad g_c&=\frac{2}{3}\,\frac{\gamma}{\omega_c}\,\frac{v_\perp}{c}\;\mathcal G(\Omega),
\label{eq:threshold}\\
\mathcal G&=\frac{a}{\sqrt{b_4}\,\Omega\,\mathcal F\,|P|}.\nonumber
\end{align}
Equation~\eqref{eq:threshold} makes the role of the Landau dynamics explicit: the threshold is the product of the damping per cyclotron period, $\gamma/\omega_c$, and the perpendicular speed in units of $c$, divided by the efficiency $\eta$, and depends on the trap length only through $\Omega=\omega_a L/(\sqrt a\,v_\perp)$. For $a=b_4=1$ and $h=b$ the minimum of $\tfrac23\mathcal G$ is $0.581$ at $\Omega=0.72$; the uniform-drive formula ($h=1$) would give $0.503$, i.e.\ it underestimates the threshold by $13\%$ there and by up to $30\%$ near $\Omega=\sqrt5$, where $P=0.70$ (Fig.~\ref{fig:setup}b). For $\gamma=0$ the threshold vanishes: any $\Lambda>0$ produces a stochastic layer.

Two consistency conditions follow. The quasi-static treatment of the field requires $\omega_aL/c\ll1$; at the resonance $\Omega\sim1$ this is $\omega_aL/c\simeq\sqrt a\,v_\perp/c$, automatically satisfied for non-relativistic motion (and it makes $\eta\sim(v_\perp/c)^2$ in case~(ii)). Adiabaticity requires $r_L\ll L$, which with Eq.~\eqref{eq:params} is $\omega_c/\omega_0\gg1$ (here $\omega_c/\omega_0=25$).

\textit{Test against the full Lorentz-force dynamics.}---We integrated the full three-dimensional Lorentz-force equation with a Boris scheme, using the paraxial trap field built from Eq.~\eqref{eq:profile} and, as a test field, the idealized profile-weighted form $\mathbf E=-g_{a\gamma}\theta(t)\mathbf B(\mathbf r)$ ($\eta=1$, $h=b$), \emph{including} its transverse components (units $m=q=B_0=L=1$, $a=b_4=1$, $\mu=8\times10^{-4}$, so $\omega_c/\omega_0=25$). The test therefore validates the guiding-centre reduction for this field; the case-(ii) field has a different vector structure and was not simulated in 3D. Details are in the Supplemental Material.

\begin{figure}[t]
\centering
\includegraphics[width=0.95\columnwidth]{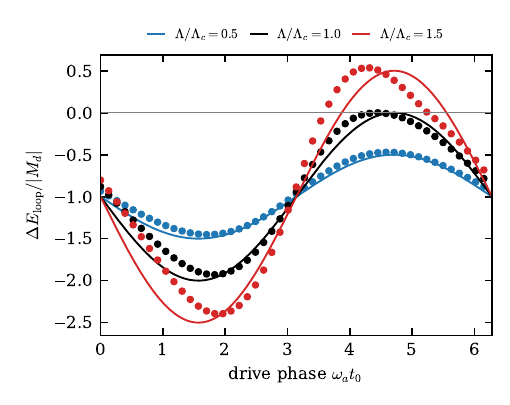}
\caption{Kinetic-energy change of a particle traversing one separatrix loop in the \emph{full 3D} Lorentz-force dynamics (points), versus drive phase, for $\Lambda/\Lambda_c=0.5,1,1.5$, normalized by $|M_d|$. Lines: Melnikov prediction $M_d+M_f(t_0)$, Eq.~\eqref{eq:Mf}. $\Omega=1$, $\gamma=0.01\omega_0$. Below threshold $\Delta E<0$ for all phases; above threshold it changes sign.}
\label{fig:melnikov3d}
\end{figure}

\emph{Melnikov function.} We started the particle on the unperturbed separatrix at $z=0.01\,z_h$ near the saddle and integrated one homoclinic excursion---out to the turning point near $z_h$ and back to the section, or until it is reflected near the saddle---with the drive phase $\omega_at_0$ referenced to the turning point of the unperturbed orbit. The kinetic-energy change versus $\omega_at_0$ (Fig.~\ref{fig:melnikov3d}) is the energy-gain function measured directly in 3D, to be compared with $M_d+M_f$. At $\Omega=1$ and $\gamma=0.01\omega_0$, the fitted offset and the amplitude of the $\sin\omega_at_0$ component agree with $M_d$ and $|M_f|$ to $7\%$ and $5\%$ at $\Lambda=\Lambda_c$ (to $10\%$ and $8\%$ at $1.5\Lambda_c$), and the cosine component is below $4\%$ of the sine component at all three amplitudes. The same deficits appear when the identical protocol is run on the reduced one-dimensional equation, so they are not an effect of the gyromotion or of finite adiabaticity; they reflect the finite stopping point of the integration and the first-order nature of the theory. The 3D sign change of $\Delta E$---the numerical analogue of the simple zeros of $M$---occurs at $\Lambda_c^{\rm 3D}=(0.97$--$0.98)\Lambda_c$. Replacing $h=b$ by a uniform drive would shift the predicted threshold by $\approx17\%$ at this $\Omega$ ($P=0.833$), larger than this scatter.

\begin{figure*}[t]
\centering
\includegraphics[width=0.78\textwidth]{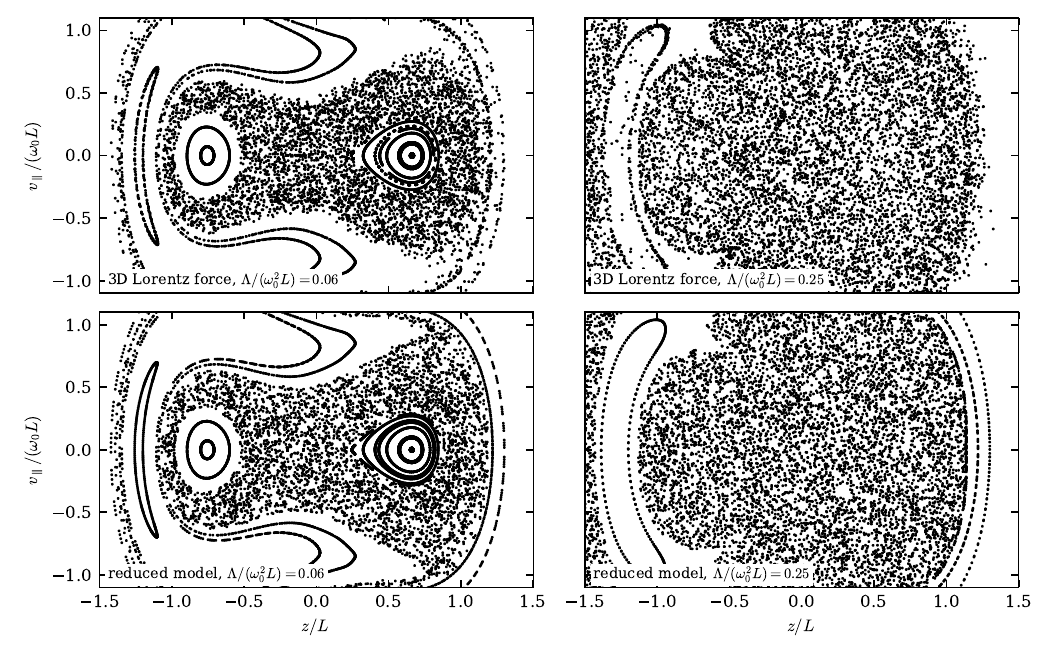}
\caption{Stroboscopic $(z,v_\parallel)$ sections at multiples of the drive period, $\gamma=0$, $\Omega=1$. Top: full 3D Lorentz-force orbits. Bottom: reduced model, Eq.~\eqref{eq:parallel}. Left: $\Lambda/(\omega_0^2L)=0.06$; right: $0.25$. Both models show the same island chain, the same stochastic layer around the separatrix and the same growth of the chaotic sea with drive. Individual chaotic orbits diverge between models after a few drive periods, as they must; regular orbits do not.}
\label{fig:poincare}
\end{figure*}

\emph{Phase space.} Figure~\ref{fig:poincare} compares stroboscopic sections of the full 3D motion with those of the reduced equation~\eqref{eq:parallel} at $\gamma=0$. The regular islands and the stochastic layer coincide in location and extent, and the layer widens with $\Lambda$ as expected from the splitting of the separatrix. This is the numerical statement that the reduction is controlled: the particle's gyration, which the reduced model removes, does not alter the structure of the longitudinal dynamics.

\begin{figure}[t]
\centering
\includegraphics[width=0.9\columnwidth]{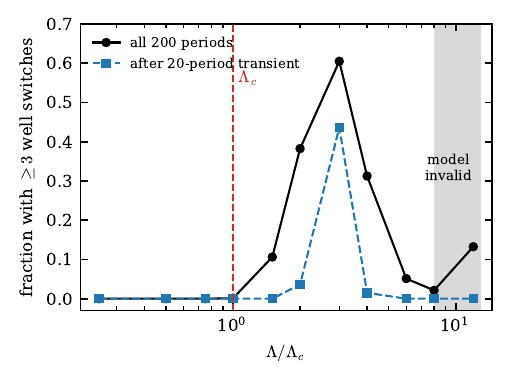}
\caption{Fraction of $800$ random initial conditions making at least three well switches versus $\Lambda/\Lambda_c$ (reduced model, $\gamma=0.1\omega_0$, $\Omega=1$): counted over all 200 drive periods (circles) and after discarding the first 20 periods (squares). The dashed line is the Melnikov threshold; the region beyond $\simeq8\Lambda_c$ is outside the validity of the model (see text).}
\label{fig:transient}
\end{figure}

\emph{Chaos with dissipation: what the threshold controls.} In the damped problem the Melnikov threshold marks the onset of a horseshoe, hence of \emph{transient} chaotic motion, not necessarily of a sustained strange attractor. We quantified this in the reduced model at $\gamma=0.1\omega_0$ by launching $800$ orbits uniformly in $|z|<1.25L$, $|v_\parallel|<\omega_0L$ and counting well-to-well switches over 200 drive periods, with the well label sampled once per period and a hysteresis band $|z|<0.3L$ (Fig.~\ref{fig:transient}). The fraction of orbits making $\ge3$ switches is zero for $\Lambda\le0.75\Lambda_c$, $0.1\%$ at $\Lambda_c$, and grows to $10\%$, $39\%$ and $61\%$ at $1.5,2$ and $3\Lambda_c$, consistent with the horseshoe onset at $\Lambda_c$; most of this is transient. If the first 20 periods are discarded, sustained switching survives only in a window around $3\Lambda_c$ ($42\%$ of orbits, mean $9$ switches in the remaining 180 periods; $4\%$ at $2\Lambda_c$, $2\%$ at $4\Lambda_c$, none at $\ge6\Lambda_c$). Counts depend on this definition and were not tested for longer times. Beyond $\simeq8\Lambda_c$ the drive force reaches $\sim40$--$60\%$ of the mirror force at $|z|\simeq1.2L$, so both the quartic truncation and first-order theory fail and the counts there (including the rise at $12\Lambda_c$) are not reliable. In an independent scan of the largest Lyapunov exponent (13 amplitudes, 6 random initial conditions each) a clearly positive exponent appeared only at $3\Lambda_c$ (one orbit with $\lambda\approx0.12\,\omega_0$, a second only marginally positive); we therefore make no claim about a persistent strange attractor.

\textit{Scope and observability.}---Our result is a statement about the guiding-centre dynamics along a field with a central hill, for a given drive efficiency $\eta$ and profile $h$. Equation~\eqref{eq:threshold} sets the axion amplitude $g_{a\gamma}\theta_0$ above which the driven motion is chaotic. For a dark-matter axion the amplitude is $g_{a\gamma}\theta_0=g_{a\gamma}\sqrt{2\rho_{\rm DM}}/m_a$; with $\rho_{\rm DM}=0.4~{\rm GeV\,cm^{-3}}$, $m_a=10^{-5}$~eV this is $2.5\times10^{-19}$ for $g_{a\gamma}=10^{-12}~{\rm GeV^{-1}}$. Even an idealized cold-electron trap with $\gamma/\omega_c=10^{-12}$ and $v_\perp/c=10^{-4}$ has $g_c\simeq6\times10^{-17}$ even for $\eta=1$ (an upper bound on the efficiency), and case~(ii) has $\eta\sim(v_\perp/c)^2/4\sim10^{-9}$, which raises the threshold by a further factor $\sim4\times10^{8}$. The chaos described here is therefore not a dark-matter signal; it is relevant, if at all, to platforms with an effective $\theta$ of much larger amplitude confined to the trap, for which $\eta<1$ and $h$ follow from the boundary-value problem; their realizability, $\gamma$ and geometry we do not assess. A spatially modulated $\theta(\mathbf r)$ would add transverse electric fields that couple directly to the gyrophase, beyond the guiding-centre description used here; that route needs its own derivation and is not attempted. The resonance $\Omega\sim1$ is a condition on $v_\perp/L$ and is therefore particle specific. Quantitative predictions for astrophysical or condensed-matter platforms \cite{duncan1992,arvanitaki2010,burkov2011,zyuzin2012} would require a global field solution for each geometry.

\textit{Conclusion.}---A time-dependent axion background acts on a charged particle in a magnetic trap as a field-aligned drive, with amplitude and profile fixed by global boundary conditions. Once the field has a longitudinal hill the integrable Landau problem becomes a driven double-well system. The resulting chaos threshold is closed-form, tied to $\omega_c$, $v_\perp$, $\Omega$ and the efficiency $\eta$, differs quantitatively from the standard Duffing result through the profile factor $P(\Omega)$, and is confirmed by full 3D simulations for an idealized profile-weighted test field. For dark-matter axions it lies far beyond the available amplitude.

\clearpage
\onecolumngrid
\appendix
\section*{Supplemental Material}

\subsection{Axion-induced field: local solution versus global solution}
In units $c=1$ the axion-modified equations for homogeneous $\theta(t)$ are $\nabla\!\cdot\!\mathbf E=\rho$, $\nabla\times\mathbf B-\partial_t\mathbf E=\mathbf J+g_{a\gamma}\dot\theta\mathbf B$, $\nabla\!\cdot\!\mathbf B=0$, $\nabla\times\mathbf E=-\partial_t\mathbf B$ (the $\nabla\theta$ terms vanish). In a current-free region with curl-free $\mathbf B_{\rm ext}$, $\partial_t\mathbf E=-g_{a\gamma}\dot\theta\mathbf B_{\rm ext}$ is solved locally by $\mathbf E=-g_{a\gamma}\theta\mathbf B_{\rm ext}$, which satisfies Gauss's and Faraday's laws there. This local solution fails Faraday's law where $\nabla\times\mathbf B_{\rm ext}=\mathbf J_{\rm coil}\neq0$, and it does not vanish for static $\theta$, whereas a constant $\theta$ is invisible; the physical solution is therefore fixed by the global problem \cite{ouellet2019}.

\emph{Solenoid example (space-filling $\theta$).} For an infinite solenoid of radius $R$ with static $B_0\hat z$ inside, $\mathbf J_{\rm eff}=g_{a\gamma}\dot\theta B_0\hat z$ is uniform for $r<R$, so quasi-statically $\delta B_\phi=\tfrac12g_{a\gamma}\dot\theta B_0\,r$, of relative order $g_{a\gamma}\theta_0(\omega_aR)$. For $\mathbf E=E_z(r)\hat z$ Faraday's law gives $-\partial_rE_z=-\partial_t\delta B_\phi=-\tfrac12g_{a\gamma}\ddot\theta B_0r$, and with $E_z(R)=0$, $E_z=\tfrac14g_{a\gamma}\ddot\theta B_0(r^2-R^2)$. On axis $E_z=\tfrac14g_{a\gamma}\theta_0\omega_a^2R^2B_0\cos\omega_at$, i.e.\ $\eta=\tfrac14(\omega_aR/c)^2$. This is second order in $\omega_aR$ and uniform along the axis ($h=1$). The wall boundary condition $E_z(R)=0$ is an assumption of this example.

\emph{Confined $\theta$.} When $\theta$ is supported only inside a region $V$, $\nabla\theta$ at $\partial V$ gives $\nabla\!\cdot\!\mathbf E=-g_{a\gamma}\nabla\theta\!\cdot\!\mathbf B$, i.e.\ a jump $E_{{\rm out},n}-E_{{\rm in},n}=g_{a\gamma}\theta_0B_n$. For an infinite slab perpendicular to a uniform $\mathbf B$ this gives the capacitor result $\mathbf E=-g_{a\gamma}\theta\mathbf B$ inside ($h=1=b$). For a bounded region in a nonuniform field the local form $\mathbf E_{\rm in}=-g_{a\gamma}\theta_0\mathbf B_{\rm ext}$ cannot be the solution: it would force $E_{{\rm out},n}=0$ on $\partial V$; the exterior field is curl- and divergence-free and decays at infinity, so it would vanish, hence $E_{\tan}=0$ on $\partial V$ and $B_{\tan}=0$ there; the magnetic scalar potential ($\mathbf B=-\nabla\phi_m$) would then be constant on $\partial V$ and harmonic inside, hence constant, and $\mathbf B=0$ in $V$. Therefore $\eta<1$ and $h\neq b$ in general: $\eta$ and $h$ must be obtained from the boundary-value problem for the specific geometry (a conducting sample additionally screens $E_\parallel$). We do not solve it here; $h=b$ in the main text is an idealized test profile, $h=1$ the uniform drive, and the dynamics results hold for any $h$.

\subsection{Guiding-centre reduction}
For $r_L\ll L$, the magnetic moment $\mu=mv_\perp^2/2B$ is an adiabatic invariant with corrections of relative order $\omega_0/\omega_c$ and $\omega_a/\omega_c$. With $\mathbf E\parallel\mathbf B$ the guiding-centre velocity has no $\mathbf E\times\mathbf B$ part and $m\ddot z=-\mu\partial_sB+qE_\parallel$ along the field line, which on the axis of an axisymmetric trap reduces to Eq.~(2). Guiding centres on the axis stay on it by axisymmetry: on the axis $\nabla B$ and the field-line curvature are axial, so the gradient, curvature and $\mathbf E\times\mathbf B$ drifts, which are azimuthal off axis, vanish. (A central maximum of $B$ on the axis is a saddle of $|B|$, radially a minimum, but the radial mirror force changes sign at the wells, so it is not the confining mechanism.) Damping $\gamma$ is introduced phenomenologically (collisions or radiation reaction). In the $\gamma\to0$ limit the system is Hamiltonian with $H=p^2/2m+\mu B_0\,b(z)+m\Lambda\cos(\omega_at)\,G(z)$, $G'=h$, periodically driven.

\subsection{Melnikov integrals with a profile-weighted drive}
Let $\tau=\omega_0t$, $\Omega=\omega_a/\omega_0$, $s=z_h/L=\sqrt{a/b_4}$ and $h=1+h_2z^2/L^2+h_4z^4/L^4$. With $G(z)=z+\tfrac{h_2}{3L^2}z^3+\tfrac{h_4}{5L^4}z^5$,
\[
\int\dot z_0\,h(z_0)\sin\omega_at\,dt=-\omega_a\int G(z_0)\cos\omega_at\,dt=-\Omega\,L\,s\!\left[F_1+\tfrac{h_2s^2}{3}F_3+\tfrac{h_4s^4}{5}F_5\right],
\]
with $F_n=\int\mathrm{sech}^n\tau\cos\Omega\tau\,d\tau$. The standard results are $F_1=\pi\,\mathrm{sech}(\pi\Omega/2)\equiv\mathcal F$, $F_3=\tfrac12(1+\Omega^2)\mathcal F$, $F_5=\tfrac1{24}(1+\Omega^2)(9+\Omega^2)\mathcal F$, so the bracket is $\mathcal F\,P$ with $P=1+A(1+\Omega^2)/6+B(1+\Omega^2)(9+\Omega^2)/120$, $A=h_2s^2$, $B=h_4s^4$. For $h=b$: $A=-\kappa$, $B=\kappa$, $\kappa=a^2/b_4$, giving $P=1+\kappa(\Omega^4-10\Omega^2-11)/120$. For $\kappa>10/3$ this changes sign (e.g.\ $P(\sqrt5)=-0.2$ for $a=2$, $b_4=1$); the threshold formula uses $|P|$ and fails near $P=0$. Since $\dot z_0\,h$ is odd, the $\cos\omega_at$ component vanishes. The dissipative integral is $\int\dot z_0^2dt=\tfrac23\omega_0z_h^2$. The closed forms were checked against direct quadrature for five parameter sets ($a,b_4,\Omega$), with agreement to machine precision.

\subsection{Numerical methods}
\emph{3D integration.} The Boris pusher (second order, volume preserving) is used with step $\Delta t=0.05$ for the separatrix-loop test and $\Delta t=T_a/1600$ for the stroboscopic sections. Units are $m=q=B_0=L=1$, so $\omega_c=1$ on the axis. The magnetic field is the paraxial expansion of the on-axis profile: $B_z=b-\tfrac{r^2}{4}b''+\tfrac{r^4}{64}b''''$, $B_r=-\tfrac r2b'+\tfrac{r^3}{16}b'''$. For the quartic $b$ of Eq.~(3) the series terminates, so $\nabla\!\cdot\!\mathbf B=0$ and $\nabla\times\mathbf B=0$ hold exactly (numerically $\sim10^{-10}$). The test field is $\mathbf E=-\Lambda\cos(\omega_a(t+t_0))\mathbf B(\mathbf r)$ with all three components (idealized profile-weighted drive, $\eta=1$, $h=b$). Initial conditions are gyro-phase $\pi$ at fixed $\mu=8\times10^{-4}$ ($v_\perp=\sqrt{2\mu B}$), so $\omega_0=\sqrt{2\mu}=0.04$.

\emph{Separatrix-loop test.} The particle is started on the unperturbed separatrix at $z=0.01z_h$ with the separatrix longitudinal velocity, at time $t=-T$ with $\cosh(\omega_0T)=z_h/0.01z_h$, so that $t=0$ is the turning point of the unperturbed sech orbit and the drive phase is $\omega_at_0$ relative to it. It is integrated until it has turned around near $z_h$ and either returns below $z=0.01z_h$ or is reflected ($v_z\ge0$) near the saddle; the kinetic-energy change is recorded at that point. For energy-losing phases the particle does not return to the section: it is reflected at $z\simeq\sqrt{2|\Delta E|}/\omega_0$, so the stopping rule must include reflection (in the reduced model all 48 phases are reflected at $0.5\Lambda_c$). Friction is applied to the velocity component along the local field direction. Forty-eight drive phases are sampled; the fit is $\Delta E=c_0+c_1\sin\omega_at_0+c_2\cos\omega_at_0$. Results at $\Omega=1$, $\gamma=0.01\omega_0$: $(c_0,c_1,c_2)=(-1.02,-0.52,0.02)\times10^{-5}$ at $0.5\Lambda_c$; $(-1.00,-1.01,0.03)\times10^{-5}$ at $\Lambda_c$; $(-0.96,-1.48,0.02)\times10^{-5}$ at $1.5\Lambda_c$, against predictions $c_0=M_d=-1.067\times10^{-5}$ and $c_1=-(0.5,1.0,1.5)\times1.067\times10^{-5}$. The reduced one-dimensional equation with the same protocol gives $(c_0,c_1)=(-1.014,-0.520)$, $(-0.992,-1.013)$, $(-0.953,-1.479)$ in the same units, i.e.\ the same deficits ($-2.4\%$, $-5.0\%$, $-7.6\%$ in $c_1$); these coefficients are unchanged to the quoted digits when the step is reduced from $0.05$ to $0.0125$.

\emph{Reduced model.} Equation~(2) was integrated with fixed-step RK4 ($40$--$400$ steps per drive period). RK4 is not symplectic; for the $\gamma=0$ sections we did not test drift beyond the 400 periods shown, and a symplectic integrator would be preferable for longer runs.

\emph{Switch counts.} 800 initial conditions drawn uniformly in $|z|<1.25L$, $|v_\parallel|<\omega_0L$, $\gamma=0.1\omega_0$, 200 periods, $40$ RK4 steps per period. The well label is $\mathrm{sign}(z)$ sampled once per drive period, held unchanged while $|z|<0.3L$ (hysteresis); a switch is a change of label. ``After transient'' counts only periods $21$--$200$. Counts depend on this definition (continuous zero crossings versus stroboscopic labels, with or without hysteresis or a discarded transient); we report this one and the transient-discarded variant.

\subsection{Limits of the analysis}
The nonlinear-dynamics results (reduction, Melnikov function, threshold formula) hold for a field-aligned drive of the form of Eq.~(1) with the stated $\eta$ and $h$; the 3D test used the idealized profile-weighted field only. The efficiency $\eta$ and profile $h$ require a global boundary-value solution for each geometry. Residual few-percent differences between the 3D and Melnikov predictions are present already in the reduced model and are consistent with the finite stopping point and first-order nature of the theory. The Melnikov criterion establishes transverse homoclinic intersection, not a persistent attractor; sustained switching was found only in a window near $3\Lambda_c$ and was not tested for longer times. A spatially modulated axion lump, which couples to the gyrophase beyond the guiding-centre approximation, is not analysed.


\begin{thebibliography}{99}
\bibitem{landau1930} L. Landau, Z. Phys. \textbf{64}, 629 (1930).
\bibitem{wilczek1987} F. Wilczek, Phys. Rev. Lett. \textbf{58}, 1799 (1987).
\bibitem{sikivie1983} P. Sikivie, Phys. Rev. Lett. \textbf{51}, 1415 (1983); \textbf{52}, 695(E) (1984).
\bibitem{ouellet2019} J. L. Ouellet and Z. Bogorad, Phys. Rev. D \textbf{99}, 055010 (2019).
\bibitem{trajectory2024} Y. Garnica and J. Barranco, Modified electron trajectory due to axion dark matter background, arXiv:2409.04648.
\bibitem{melnikov1963} V. K. Melnikov, Trans. Moscow Math. Soc. \textbf{12}, 1 (1963).
\bibitem{guckenheimer1983} J. Guckenheimer and P. Holmes, \textit{Nonlinear Oscillations, Dynamical Systems, and Bifurcations of Vector Fields} (Springer, New York, 1983).
\bibitem{wiggins1990} S. Wiggins, \textit{Introduction to Applied Nonlinear Dynamical Systems and Chaos} (Springer, New York, 1990).
\bibitem{holmes1979} P. Holmes, Philos. Trans. R. Soc. A \textbf{292}, 419 (1979).
\bibitem{moon1979} F. C. Moon and P. J. Holmes, J. Sound Vib. \textbf{65}, 275 (1979).
\bibitem{duncan1992} R. C. Duncan and C. Thompson, Astrophys. J. Lett. \textbf{392}, L9 (1992).
\bibitem{arvanitaki2010} A. Arvanitaki, S. Dimopoulos, S. Dubovsky, N. Kaloper, and J. March-Russell, Phys. Rev. D \textbf{81}, 123530 (2010).
\bibitem{burkov2011} A. A. Burkov and L. Balents, Phys. Rev. Lett. \textbf{107}, 127205 (2011).
\bibitem{zyuzin2012} A. A. Zyuzin and A. A. Burkov, Phys. Rev. B \textbf{86}, 115133 (2012).
\end{thebibliography}
\end{document}